\documentclass[aps,prl,twocolumn,superscriptaddress,longbibliography]{revtex4-2}
\usepackage{graphicx,amsmath,amssymb,bm,xcolor,tikz}
\usetikzlibrary{arrows.meta}
\newcommand{\kap}{\kappa}
\newcommand{\kapm}{\kappa_{\mathrm m}}
\newcommand{\kapEP}{\kappa_{\mathrm{EP}}}
\newcommand{\kapP}{\kappa_{\mathrm P}}
\newcommand{\us}{\,\mu\mathrm{s}}

\begin{document}
\title{Sympathetic Cooling at an Exceptional Point}
\author{Duanyang Wang}
\affiliation{Duke Quantum Center, Duke University, Durham, NC 27701, USA}
\affiliation{Department of Physics, Duke University, Durham, NC 27708, USA}

\author{Lu Qi}
\email{lu.qi@duke.edu}
\affiliation{Duke Quantum Center, Duke University, Durham, NC 27701, USA}
\affiliation{Department of Electrical and Computer Engineering, Duke University, Durham, NC 27708, USA}

\author{Kenneth R. Brown}
\email{kenneth.r.brown@duke.edu}
\affiliation{Duke Quantum Center, Duke University, Durham, NC 27701, USA}
\affiliation{Department of Electrical and Computer Engineering, Duke University, Durham, NC 27708, USA}
\affiliation{Department of Physics, Duke University, Durham, NC 27708, USA}
\affiliation{Department of Chemistry, Duke University, Durham, NC 27708, USA}
\date{\today}

\begin{abstract}
Coherent coupling to a damped auxiliary mode provides a common route to
cooling and resetting oscillators, but excessive dissipation can suppress
the exchange that removes excitation. In the resonant two-mode model,
the damping that maximizes the asymptotic cooling rate lies at a
second-order exceptional point (EP), $\kap=4G$, where $G$ is the angular
coupling rate and $\kap$ the energy damping rate of the auxiliary mode.
We test this prediction with single-phonon injection in a
Ca$^+$--CaOH$^+$ crystal, coupling a molecule-dominated radial mode to a
continuously laser-cooled axial mode. Independent control of the
exchange and damping lets us tune the system across the EP.
Time-domain population measurements support a crossover from oscillatory
exchange to overdamped relaxation, a splitting of the inferred decay
rates, and a turnover of the normalized cooling rate near the EP.
The experiment connects EP dynamics
to quantum motional cooling and the broader problem of dissipative
oscillator reset.
\end{abstract}
\maketitle

In trapped-ion experiments, sympathetic cooling uses a laser-cooled auxiliary ion to remove motional
energy while preserving the internal states of the species under study.
It is widely used in quantum information processing
and precision spectroscopy \cite{Rosenband2008Science,Chou2017,Sinhal2020}, but its efficiency can vary sharply among the normal modes of an ion crystal \cite{Hou2024,Fabrikant2024}.
A mode can remain hot if the coolant ion participates weakly in that mode or if its motion in that mode has only a small projection along the cooling laser's wave vector. The residual motional energy can degrade the performance of subsequent operations.
This can occur when a molecular ion is cooled by an atomic ion of substantially different mass \cite{Wubbena2012}.
Because the radial confinement depends on mass, the molecular ion can oscillate in a radial mode
while the atomic ion remains nearly at rest.
Motional energy in this nearly dark mode can be transferred coherently to a mode that the laser cools efficiently.
Hou \emph{et al.}\ interleaved cooling with parametrically driven mode swaps \cite{Hou2024},
and Fabrikant \emph{et al.}\ used adiabatic passage through avoided crossings to exchange the mode occupations
before recooling the fast-cooling mode \cite{Fabrikant2024}.
Hou \emph{et al.}\ also demonstrated cooling while the modes were coupled \cite{Hou2024}.
These methods are useful for two-species ion clocks \cite{Rosenband2008ICOLS,Dawel2026}, highly charged ion experiments \cite{King2021PRX}, and molecular-ion quantum logic spectroscopy \cite{Qi2026DPQL}.
During continuous cooling, motional energy transferred to the laser-cooled mode can flow back to the radial mode before being removed by laser cooling. The balance between coherent exchange and dissipation
therefore determines how quickly the radial mode cools.

The same mechanism exists beyond ion traps. A mode coherently coupled to a lossy auxiliary oscillator is a basic model of cavity-optomechanical cooling \cite{Aspelmeyer2014,Verhagen2012} and superconducting-resonator reset \cite{Partanen2019}.
The coupled pair relaxes through two normal modes, and on resonance they coalesce at an exceptional point (EP)
that separates oscillatory exchange from overdamped relaxation \cite{Miri2019,Ozdemir2019,Minganti2019}.
At fixed coupling, the asymptotic cooling rate peaks at the EP \cite{Zhou2023}.

Experiments with mechanical and microwave resonators have probed energy transfer and dissipation
near EPs by measuring spectra and following the evolution of classical or thermal excitations
\cite{Xu2016,Partanen2019,PRL2025darkmode,PNAS2025dimer,Zhang2018PhononLaser}.
Quantum experiments have also explored EPs in atomic internal-state
dynamics, photonic interference, and cavity-photon lifetime control
\cite{Ding2021PRL,Wu2026LEP,Klauck2025,Chen2025Lifetime,Naghiloo2019,Wu2019Spin}.

Here we study how the balance between coherent exchange and dissipation controls sympathetic cooling at the single-phonon level.
In a Ca$^+$--CaOH$^+$ crystal, static coupling connects a molecule-dominated radial mode to an axial breathing mode,
which is continuously cooled by electromagnetically induced transparency (EIT).
We prepare a single phonon and measure the remaining motional excitation at different cooling times,
with the coupling and damping rates independently calibrated.
The measured dynamics support a crossover from oscillatory exchange to overdamped relaxation
and a turnover in the normalized cooling rate near the predicted EP.

\begin{figure}[t]
\centering
\includegraphics[width=\columnwidth]{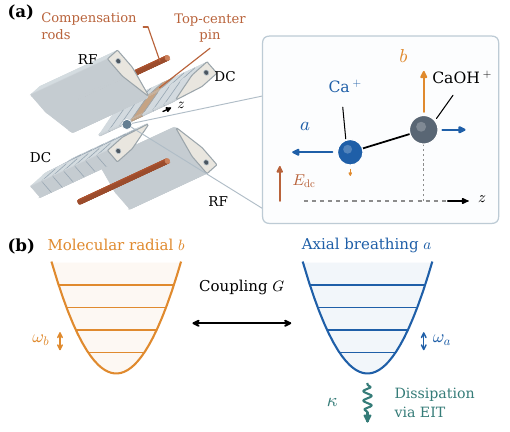}
\caption{Controlling exchange and dissipation in a two-ion crystal.
(a) The highlighted compensation rods and central dc segment produce a
radial dc field $E_{\rm dc}$. It displaces the ions by different amounts
from the rf null, tilting the Ca$^+$--CaOH$^+$ crystal and creating
static axial--radial coupling $G$.
The enlargement combines the molecular radial mode $b$ (orange) and
axial breathing mode $a$ (blue). Displacement arrows reflect the
mass-weighted participations and ion masses, with independent scales for
the two modes. (b) The harmonic potentials represent these same crystal
modes. Through coherent exchange $G$, EIT cooling on Ca$^+$ removes
excitation from $b$ via $a$. The beam power sets the energy damping
rate $\kap$ of $a$, and the rf amplitude tunes
$\Delta=\omega_a-\omega_b$. On resonance, with negligible direct
damping of $b$, the reference-model EP is $\kap=4G$.
Electrode geometry is schematic.}
\label{fig:one}
\end{figure}

\emph{Cooling model.}---We consider a target mode $b$
coherently coupled to an auxiliary mode $a$ whose energy
decays at rate $\kap$ [Fig.~\ref{fig:one}(b)]. In the frame rotating at
$\omega_b$, the coherent dynamics are described by
\begin{equation}
H=\Delta a^\dagger a+G(a^\dagger b+ab^\dagger),
\label{eq:H}
\end{equation}
where $\Delta=\omega_a-\omega_b$ is the detuning of the two
modes and $G$ is the coupling. On resonance and in the absence of damping,
the mode populations oscillate at angular frequency $2G$.

The reference model assumes resonance and negligible direct damping
of mode $b$. The mode amplitudes then obey
$\tfrac{d}{dt}(\langle a\rangle,\langle b\rangle)^{T}
=M(\langle a\rangle,\langle b\rangle)^{T}$, where the generator $M$ and
its eigenvalues are
\begin{equation}
M=\begin{pmatrix}-\kap/2&-iG\\-iG&0\end{pmatrix},
\qquad \lambda_\pm=-\kap/4\pm\sqrt{-u},
\label{eq:M}
\end{equation}
where $u=G^2-(\kap/4)^2$.
For $u>0$, modes $a$ and $b$ exchange energy, and the two
eigenmodes of $M$ have the same amplitude decay rate, $\kap/4$.
For $u<0$, the exchange is overdamped and the eigenmodes have
distinct amplitude decay rates,
$\Gamma_{\rm slow,fast}=\kap/4\mp\sqrt{-u}$. At the boundary $u=0$,
the eigenvalues and eigenvectors of $M$ coalesce, giving an EP at $\kapEP=4G$.

Background heating and the finite cooling limit of EIT leave a residual
motional population even when no phonon is injected. At each cooling
time, we compare the sideband signals with and without
phonon injection to determine how much of the added excitation
remains. In the
linear Markovian model, the two sequences have the same background
diffusion, so its contribution cancels when we take the difference of
their second moments.

We use only the total excess occupation of the two modes,
$n(t)=\langle a^\dagger a+b^\dagger b\rangle_{\rm inj}
-\langle a^\dagger a+b^\dagger b\rangle_{\rm no\mbox{-}inj}$.
For an initial excitation with a component in the slow mode, the long-time decay rate of $n(t)$ is $2\Gamma_{\rm slow}$,
twice the slowest amplitude decay rate
\cite{Arkhipov2022Quantum,SM}.
\begin{equation}
\gamma_{\rm cool}=2\Gamma_{\rm slow}=
\begin{cases}
\kap/2,&\kap\leq4G,\\
\kap/2-2\sqrt{(\kap/4)^2-G^2},&\kap>4G.
\end{cases}
\label{eq:cooling}
\end{equation}
At fixed $G$, the cooling rate reaches its maximum of $2G$ at the EP and approaches
$4G^2/\kap$ at large damping. This strong-damping regime is related to the quantum
Zeno limit, in which rapid damping of mode $a$ suppresses coherent
transfer from mode $b$.

\emph{Experimental setup.}---We realize this model with two
motional modes of a Ca$^+$--CaOH$^+$ crystal held in a segmented blade
trap [Fig.~\ref{fig:one}(a)]. Reference~\cite{Qi2026DPQL}
describes the trap, lasers, and control system.
We load two Ca$^+$ ions and leak O$_2$ into the chamber until one of them reacts to form CaO$^+$, which then reacts with background gas to form CaOH$^+$.
Mode $a$ is the axial breathing mode (BM) at
$\omega_a/2\pi\approx0.7$\,MHz, and we cool it through the Ca$^+$
ion, whose mass-weighted participation in this mode is 67\%. Because
the radial pseudopotential scales inversely with ion mass, the
molecule-dominated radial modes have only about 2\% Ca$^+$
participation and cannot be cooled directly. We choose one of these
modes as our target mode $b$ and refer to it as the molecular radial
mode (MR).

Three controls set $\Delta$, $G$, and $\kap$.
The rf amplitude tunes $\omega_b$ through $\omega_a$. We set the detuning $\Delta/2\pi$ to 0 within a typical uncertainty of 0.25\,kHz. We find that $\Delta/2\pi$ drifts by at most 1.0\,kHz between calibrations.
A dc voltage on a compensation electrode displaces the two ions from the rf null by
different amounts, tilting the crystal.
The resulting axial--radial
cross terms in the potential give a static coupling $G$ between the MR and the BM
\cite{Qi2023,Fabrikant2024}, with $G/2\pi$ between 1.1 and 2.2\,kHz
in our measurements. We damp the BM by EIT cooling on Ca$^+$
\cite{Roos2000EIT} and adjust the power of the linearly
polarized 397\,nm beam to set $\kap$ between $6\times10^3$ and
$5.4\times10^4\,\mathrm{s^{-1}}$. Resolved 729\,nm sideband pulses cool the BM, inject single phonons, and read out its population.

\begin{figure*}[t]
\centering
\includegraphics[width=\linewidth]{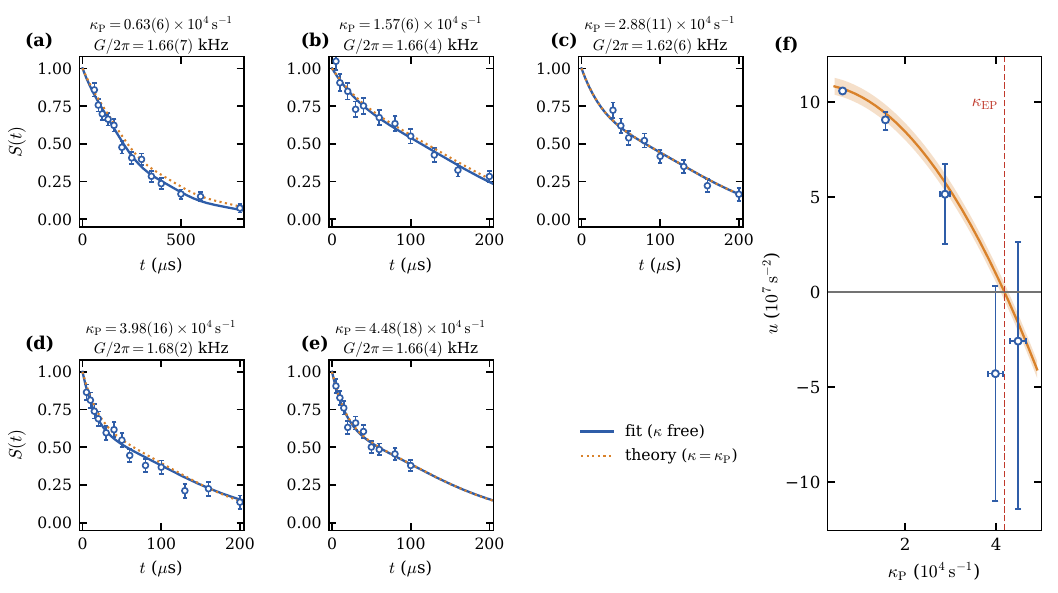}
\caption{Cooling transients at fixed coupling, $G/2\pi=1.664(34)$\,kHz.
(a)--(e) Remaining excess excitation $S(t)$, averaged over the two
initial states, at $r=6.65$, 2.66, 1.42, 1.06, and 0.93.
Panel titles give the calibrated $\kapP$ and $G$. Each measurement block
is divided by its fitted normalization. Solid curves are fits of
Eq.~(\ref{eq:S}) with $G$ fixed to its calibration and the damping rate
$\kap$ free. Dotted curves show the prediction of Eq.~(\ref{eq:S}) for the
calibrated $G$ and $\kap=\kapP$.
(f) Discriminant $u=G^2-(\kap/4)^2$ from the fitted $\kap$, versus the
calibrated $\kapP$. The band shows $u_0=G^2-(\kapP/4)^2$ with the
uncertainty of $G$, and the dashed line marks $\kapEP=4G$.}
\label{fig:two}
\end{figure*}

\emph{Time-domain measurement.}---We keep the BM and MR at their nominal
crossing throughout preparation, evolution, and readout. We first
Doppler cool all modes of the crystal.
We then apply EIT cooling to the Ca$^+$-dominated radial modes and the
axial in-phase mode, and cool the resonant BM--MR pair by EIT followed
by resolved-sideband cooling. A ground-state herald prepares
$|D,0\rangle$. A 729\,nm red-sideband $\pi$ pulse drives
$|D,0\rangle\to|S,1\rangle$, injecting a single phonon into the BM.
The phonon then oscillates between the two modes. We switch on EIT
cooling after one of two calibrated delays, with the excitation
predominantly in the BM at one delay and in the MR at the other. At the end of
the cooling interval $t$, we switch off the EIT light and let the modes
exchange excitation freely for a variable time $\tau_d$ before applying the sideband probe.

For each initial state and cooling time, we extract the fringe
offset $A$ by fitting the sideband signal to
$P(\tau_d)=A+B\cos(2G\tau_d+\phi)$. To obtain the background $F$, we
repeat the sequence with the injection pulse replaced by a carrier
$\pi$ pulse, which drives $|D,n\rangle\to|S,n\rangle$ without adding
a phonon. In the zero- and one-phonon subspace at ideal resonance,
$2(A-F)$ is proportional to the total excess occupation of the two
modes. We average the normalized excess signals from the two
initial states to obtain the remaining excitation $S(t)$. In the reference model,
averaging over any orthonormal pair of states in the single-phonon subspace gives
\begin{equation}
\begin{split}
S(t)&=\tfrac12\,\mathrm{tr}\big(e^{Mt}e^{M^\dagger t}\big)\\
&=e^{-\kap t/2}\left[\cos^2(\sqrt{u}\,t)
+\frac{G^2+\kap^2/16}{u}\sin^2(\sqrt{u}\,t)\right].
\end{split}
\label{eq:S}
\end{equation}
For $u<0$, Eq.~\eqref{eq:S} can be written in terms of hyperbolic
functions, and at the EP it reduces to $S(t)=(1+\kap^2t^2/8)e^{-\kap t/2}$.

We check the operating point before and after each data block.
Exchange oscillations give $G$ and confirm that the modes are near
resonance, with $|\Delta|/(2G)<1/3$. We determine $\kap$ from the
decay of an injected phonon with the modes detuned and denote the calibrated value by $\kapP$. From the calibrated
$G$ and $\kapP$, we calculate $u_0=G^2-(\kapP/4)^2$ for each setting.
Its sign predicts oscillatory exchange ($u_0>0$) or overdamped
relaxation ($u_0<0$) independently of the fit to the cooling transient.

\emph{From exchange to overdamped cooling.}---We measure $S(t)$ at
five damping settings with $G/2\pi$ fixed at $1.664(34)$\,kHz.
The ratio $r\equiv\kapEP/\kapP$ ranges from 6.65 at the weakest damping
to 0.93 at the strongest [Fig.~\ref{fig:two}(a)--(e)].
For each setting, we fit Eq.~(\ref{eq:S}) with $G$ fixed to its
calibration and the damping rate $\kap$ free, so that
$u=G^2-(\kap/4)^2$. The fits include data at cooling times up to $200\us$ ($800\us$
at $r=6.65$), with the normalization of each measurement block free
within its 10\% reproducibility. As $\kapP$ increases, the values of $u$
inferred from the cooling curves follow the downward trend predicted by
$u_0$ [Fig.~\ref{fig:two}(f)]. At the two settings nearest the predicted
threshold $\kapEP=4.18(9)\times10^4\,\mathrm{s^{-1}}$, the best-fit
values are negative, but both error bars cross zero.

\begin{figure*}[t]
\centering
\includegraphics[width=\linewidth]{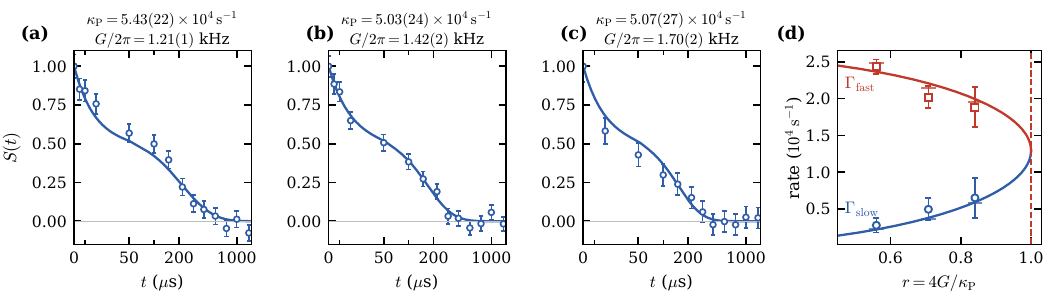}
\caption{Overdamped cooling at reduced coupling and
$\kapP\approx5\times10^4\,\mathrm{s^{-1}}$.
(a)--(c) $S(t)$ at $r=0.56$, 0.71, and 0.84, on a time axis that is
linear below $50\us$ and logarithmic above.
Panel titles give the calibrated $\kapP$ and $G$. Curves are fits of
Eq.~(\ref{eq:S}) with $\kap$ fixed at $\kapP$ and $G$ free.
(d) Amplitude decay rates $\Gamma_{\rm slow,fast}=\kapP/4\mp\sqrt{-u}$
from the fitted $u$ and calibrated $\kapP$. Curves use the mean $\kapP$
of the three settings. Ticks use each setting's own $\kapP$ and $G$.}
\label{fig:three}
\end{figure*}

To probe further into the overdamped regime, we reduce $G$ while keeping $\kapP$ near
$5\times10^4\,\mathrm{s^{-1}}$ and measure $S(t)$ at
$r=0.56$, 0.71, and 0.84 [Fig.~\ref{fig:three}(a)--(c)].
For these curves, we fix $\kap$ at its calibrated value $\kapP$
and fit $G$ using Eq.~(\ref{eq:S}). We use the fitted $G$ to calculate
$u=G^2-(\kapP/4)^2$ and infer the slow and fast amplitude decay rates $\Gamma_{\rm slow,fast}=\kapP/4\mp\sqrt{-u}$ [Fig.~\ref{fig:three}(d)].
On the overdamped side, the model predicts that the fast and slow
amplitude decay rates approach one another as $r$ increases toward 1.
The splitting inferred from the cooling transients is
$2.15(16)\times10^4\,\mathrm{s^{-1}}$ at $r=0.56$ and
$1.23(53)\times10^4\,\mathrm{s^{-1}}$ at $r=0.84$. The inferred
splittings at all three settings are consistent with the predictions
from the calibrated coupling and damping [Fig.~\ref{fig:three}(d)].

\begin{figure}[t]
\centering
\includegraphics[width=\columnwidth]{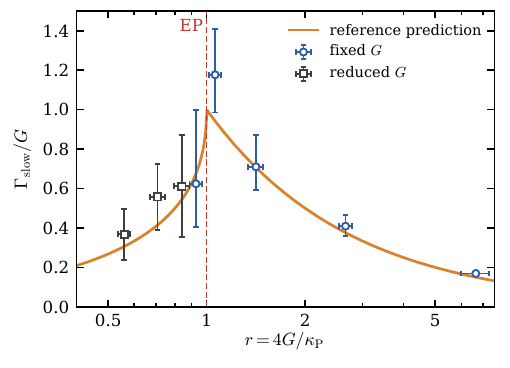}
\caption{Normalized slow relaxation rate $\Gamma_{\rm slow}/G=
\gamma_{\rm cool}/(2G)$ versus the calibrated $r=4G/\kapP$. Circles show
the fixed-$G$ settings of Fig.~\ref{fig:two}. For these points,
$\Gamma_{\rm slow}=\kap/4$ for $r>1$ and $\kap/4-\sqrt{(\kap/4)^2-G^2}$
for $r<1$, evaluated at the fitted $\kap$. Their error bars span
$\Gamma_{\rm slow}$ over the one-standard-deviation range of $\kap$.
Squares show the reduced-$G$ settings of Fig.~\ref{fig:three}, with
$\Gamma_{\rm slow}=\kapP/4-\sqrt{-u}$. Some error bars are smaller than
the symbols. The curve is the reference prediction.}
\label{fig:four}
\end{figure}

\emph{Cooling-rate turnover.}---
The long-time population cooling rate is twice the slow amplitude decay rate
inferred from each fit, $\gamma_{\rm cool}=2\Gamma_{\rm slow}$ [Eq.~(\ref{eq:cooling})].
In Fig.~\ref{fig:four} we plot this cooling rate in units of its
predicted EP value $2G$ against the calibrated ratio $r=4G/\kapP$.
All three reduced-$G$ fits give $u<0$, so we take
$\Gamma_{\rm slow}=\kapP/4-\sqrt{-u}$ from Fig.~\ref{fig:three}(d).

For the fixed-$G$ measurements in Fig.~\ref{fig:four}, we use the independently calibrated ratio $r$ to select the branch and the fitted damping $\kap$ to evaluate the rate.
For $r>1$, we use the oscillatory-branch expression $\Gamma_{\rm slow}=\kap/4$ even when the fitted damping exceeds $4G$.
Figure~S1 in the Supplemental Material \cite{SM} shows the same rates versus $4G/\kap$, with the branch selected by the fitted $\kap$.
The normalized rate estimates show an overall rise toward the predicted EP from either side.
At $r=1.06$, however, the fitted damping exceeds the independently calibrated value, giving a normalized rate estimate of $\kap/(4G)=1.18$, less than $1\sigma$ above unity.
The origin of this discrepancy remains unresolved.
One possible explanation is that the damping during cooling differs from its calibrated value and that residual detuning between the two motional modes affects the dynamics near the EP.

In the model, the turnover marks the crossover from dissipation-limited cooling to suppression of coherent exchange. We reduced $G$ for the three settings in
Fig.~\ref{fig:three}, which limits how precisely these measurements locate
the maximum at fixed $G$.

\emph{Conclusion.}---We followed the decay of a single quantum of motion in
a Ca$^+$--CaOH$^+$ crystal by measuring the total excess occupation of the molecular radial
mode and the statically coupled, EIT-cooled breathing mode.
Independent calibrations of $G$ and $\kap$ place the measurements on both sides
of the predicted EP, with $r=4G/\kapP$ ranging from 6.65 to 0.56.
The cooling transients support the crossover from oscillatory exchange to overdamped relaxation.
Fits on the overdamped side yield distinct fast and slow amplitude decay rates,
and the two data sets together support a turnover in the normalized cooling rate
near the predicted EP. Increasing the damping initially speeds up cooling because a phonon transferred
to the breathing mode is more likely to be removed before it returns to the radial mode.
Beyond the EP, stronger damping suppresses transfer to the breathing mode, and the radial mode cools more slowly.
At fixed $G$, the resonant model predicts the fastest long-time population decay at $\kap=4G$.
The decay rate there is $2G$, so increasing the coupling between the modes allows faster
cooling at a correspondingly higher damping rate.

The same system is a platform for studying EPs at the level of single motional quanta. Coupling, damping, and detuning are set by separate controls, and motional states are prepared and read out with resolved sidebands. Time-dependent control of these parameters would allow dynamical encircling of the EP \cite{Xu2016}, and coupling additional crystal modes could give access to higher-order EPs \cite{Wu2026LEP}. Experiments with
nonclassical motional states could probe how quantum coherence evolves as the system is tuned through an EP.

\begin{acknowledgments}
This work is supported by a collaboration between the U.S. DOE and other Agencies. This material is based upon work supported by the U.S. Department of Energy, Office of Science, National Quantum Information Science Research Centers, Quantum Systems Accelerator. Additional support is acknowledged from the Army Research Office (W911NF-21-1-0346 and W911NF-26-1-A063).
\end{acknowledgments}

\clearpage
\onecolumngrid
\begin{center}
\textbf{\large Supplemental Material}
\end{center}
\setcounter{equation}{0}
\renewcommand{\theequation}{S\arabic{equation}}
\setcounter{figure}{0}
\renewcommand{\thefigure}{S\arabic{figure}}

\emph{Master equation.}---With $c_a=a$ and $c_b=b$, the coherent part in
the frame rotating at $\omega_b$ is Eq.~\eqref{eq:H},
$H=\sum_{ij}h_{ij}c_i^\dagger c_j$ with
$h=\bigl(\begin{smallmatrix}\Delta&G\\G&0\end{smallmatrix}\bigr)$.
Cooling and heating enter as jumps $c_m$ and $c_m^\dagger$ on each mode,
\begin{equation}
\dot\rho=-i[H,\rho]+\sum_{m=a,b}\Big(\gamma_{m\downarrow}\mathcal D[c_m]\rho
+\gamma_{m\uparrow}\mathcal D[c_m^\dagger]\rho\Big),\qquad
\mathcal D[L]\rho=L\rho L^\dagger-\tfrac12\{L^\dagger L,\rho\}.
\label{eq:Smaster}
\end{equation}
In the Lamb--Dicke regime, EIT cooling on Ca$^+$ gives
$A_-\mathcal D[a]+A_+\mathcal D[a^\dagger]$ on the BM, with $A_\mp$ set by
the absorption of the dressed Ca$^+$ states at the red and blue motional
sidebands \cite{Roos2000EIT}. The mean occupation then obeys
$\dot{\bar n}=-(A_--A_+)\bar n+A_+$, which defines the energy decay rate
$\kap=A_--A_+$ and the steady-state occupation $\bar n_{\rm ss}=A_+/\kap$.
Electric-field noise with one-sided spectral density $S_E(\omega)$ heats a
mode of effective mass $m$ and frequency $\omega$ at
$\dot n=e^2S_E(\omega)/(4m\omega)$. In the secular approximation,
$\dot n\ll\omega$, it enters as
$\dot n\big(\mathcal D[c]+\mathcal D[c^\dagger]\big)$. Neglecting direct
damping of the MR ($\kapm=0$, estimated below), the rates are
\begin{equation}
\gamma_{a\downarrow}=\kap(\bar n_{\rm ss}+1)+\dot n_a,\qquad
\gamma_{a\uparrow}=\kap\bar n_{\rm ss}+\dot n_a,\qquad
\gamma_{b\downarrow}=\gamma_{b\uparrow}=\dot n_b .
\label{eq:Srates}
\end{equation}

\emph{Second moments.}---For $C_{ij}=\langle c_j^\dagger c_i\rangle$, each
dissipator contributes
$\tfrac12\langle L^\dagger[O,L]+[L^\dagger,O]L\rangle$ with
$O=c_j^\dagger c_i$. A cooling jump on mode $m$ gives
$-\tfrac12\gamma_{m\downarrow}(P_mC+CP_m)$, where
$P_a=\mathrm{diag}(1,0)$ and $P_b=\mathrm{diag}(0,1)$. A heating jump gives
$+\tfrac12\gamma_{m\uparrow}(P_mC+CP_m)+\gamma_{m\uparrow}P_m$, where the
constant comes from restoring normal order. With Eq.~\eqref{eq:Srates},
\begin{equation}
\dot C=MC+CM^\dagger+D,\qquad
M=-ih-\frac{\kap}{2}P_a=
\begin{pmatrix}-i\Delta-\kap/2&-iG\\-iG&0\end{pmatrix},\qquad
D=\begin{pmatrix}\kap\bar n_{\rm ss}+\dot n_a&0\\0&\dot n_b\end{pmatrix}.
\label{eq:Smoment}
\end{equation}
Heating cancels from $M$, which contains only
$\gamma_{a\downarrow}-\gamma_{a\uparrow}=\kap$, and $D$ does not depend on
$C$. At $\Delta=0$, $M$ is the generator of Eq.~\eqref{eq:M}. The heating
terms dropped in the secular approximation do not contribute to $C$, so
Eq.~\eqref{eq:Smoment} holds without that approximation.

\emph{Direct damping of the MR.}---The EIT beams couple to the Ca$^+$
displacement along $\Delta\mathbf k$, the difference of their wave
vectors. The linearly polarized beam propagates at $45^\circ$ to the trap
axis and the $\sigma$-polarized beam antiparallel to it, so the component
of $\Delta\mathbf k$ along the MR direction is at most $\sqrt2-1$ times its
axial component. The two modes are nearly degenerate and see the same EIT
absorption spectrum, so the ratio of their damping rates is the squared
ratio of their Lamb--Dicke factors. This is the ratio of the Ca$^+$
participations, 2\% in the MR and 67\% in the BM, times the squared ratio
of the $\Delta\mathbf k$ projections,
\begin{equation}
\frac{\kapm}{\kap}\le\frac{0.02}{0.67}\,\big(\sqrt2-1\big)^2
\approx5\times10^{-3}.
\label{eq:Srho}
\end{equation}
At $\kap=\kapEP$, this gives $\kapm\le0.21\times10^3\,\mathrm{s^{-1}}$.
A nonzero $\kapm$ adds $-\kapm/2$ to the MR element of $M$ and moves the
EP to $\kapEP=4G+\kapm$, a relative shift of about 0.5\% at most.

\emph{Cooling rate.}---The injected and no-injection sequences share $M$
and $D$, so the difference $C\equiv C_{\rm inj}-C_{\rm no\mbox{-}inj}$
obeys
\begin{equation}
C(t)=e^{Mt}C(0)\,e^{M^\dagger t}.
\label{eq:Sexcess}
\end{equation}
Heating therefore does not need to be modeled. The heating rates and
$\bar n_{\rm ss}$ enter only through $D$, which sets the no-injection
background but drops out of $C(t)$, $n(t)$, and $S(t)$.
For $u\neq0$, each element of $C$ in the eigenbasis of $M$ evolves as
$e^{(\lambda_k+\lambda_l^*)t}$ with $k,l=\pm$, so
$n(t)=\mathrm{tr}\,C(t)$ combines four exponentials. For $u>0$, all four
decay at $\kap/2$, and the two cross terms oscillate at $2\sqrt u$. For
$u<0$, the decay rates are $2\Gamma_{\rm slow}$, $2\Gamma_{\rm fast}$, and
$\kap/2$ (twice). For any start with a component in the slow eigenmode, the
long-time rate is therefore $\gamma_{\rm cool}=-2\,\mathrm{Re}\,\lambda_+$,
which is Eq.~\eqref{eq:cooling}. At $u=0$, $M$ is not diagonalizable, and
the rate is $\kap/2$ with polynomial prefactors in $t$.

\emph{Closed form of $S(t)$.}---The cooling interval starts from one
excitation, $\psi_a|1,0\rangle+\psi_b|0,1\rangle$, and the no-injection
sequence is taken to be in the motional vacuum. Then
$C(0)=\psi\psi^\dagger$ with $\psi=(\psi_a,\psi_b)^T$, and
$n_\psi(t)=\|e^{Mt}\psi\|^2$. Averaging over two orthonormal starts, for
which $\psi_1\psi_1^\dagger+\psi_2\psi_2^\dagger=I$, gives
$S(t)=\tfrac12\,\mathrm{tr}\big(e^{Mt}e^{M^\dagger t}\big)$ for any such
pair. At $\Delta=0$, we write $M=-\tfrac{\kap}{4}I+N$. Because $N^2=-uI$,
the exponential series sums to
\begin{equation}
e^{Mt}=e^{-\kap t/4}\Big[\cos(\sqrt u\,t)\,I
+\frac{\sin(\sqrt u\,t)}{\sqrt u}\,N\Big],\qquad
N=\begin{pmatrix}-\kap/4&-iG\\-iG&\kap/4\end{pmatrix}.
\label{eq:SexpM}
\end{equation}
In the trace, the cross terms vanish because $\mathrm{tr}(N+N^\dagger)=0$,
and $\mathrm{tr}(NN^\dagger)=2(G^2+\kap^2/16)$, which gives
Eq.~\eqref{eq:S}. For a single start, the terms
$\psi^\dagger(N+N^\dagger)\psi$ and $\psi^\dagger N^\dagger N\psi$ depend
on $\psi$, and the average removes this dependence. For $u<0$,
$\cos(\sqrt u\,t)\to\cosh(\sqrt{-u}\,t)$ and
$\sin^2(\sqrt u\,t)/u\to\sinh^2(\sqrt{-u}\,t)/(-u)$, so $S(t)$ decays as
$e^{-2\Gamma_{\rm slow}t}$ at long times. At $u=0$,
$e^{Mt}=e^{-\kap t/4}(I+Nt)$ and $S(t)=(1+\kap^2t^2/8)\,e^{-\kap t/2}$.

\begin{figure}[h]
\centering
\includegraphics[width=0.5\textwidth]{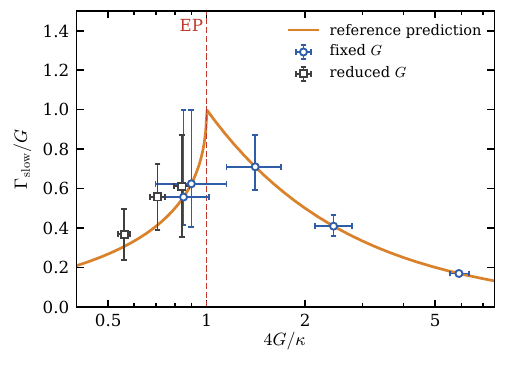}
\caption{Normalized slow relaxation rate $\Gamma_{\rm slow}/G$ versus
$4G/\kap$. Circles show the fixed-$G$ settings, evaluated at the fitted
$\kap$. Squares show the reduced-$G$ settings at $r=4G/\kapP$. Error bars
on the circles span $\Gamma_{\rm slow}$ and $4G/\kap$ over the
one-standard-deviation range of $\kap$. The curve is the reference
prediction of Eq.~(\ref{eq:cooling}).}
\label{fig:S1}
\end{figure}

\emph{Cooling rate versus fitted damping.}---Figure~\ref{fig:S1} shows the
normalized rates of Fig.~\ref{fig:four} against $4G/\kap$ instead of the
calibrated $r=4G/\kapP$. For each fixed-$G$ setting, $G$ is fixed to its
calibration and $\kap$ is the fitted damping. In Fig.~\ref{fig:four}, the
calibrated $r$ selects the branch of Eq.~\eqref{eq:cooling}. In
Fig.~\ref{fig:S1}, the fitted $\kap$ selects it, so $\Gamma_{\rm slow}$ and
$4G/\kap$ both follow from the fitted $\kap$. The fixed-$G$ points
therefore lie on the reference curve, and their horizontal positions
compare the fitted $\kap$ with $4G$. At $r=1.06$ and 0.93, the fitted
$\kap$ exceeds $4G$, and its one-standard-deviation range includes
$\kap=4G$, where $\Gamma_{\rm slow}/G=1$. The reduced-$G$ settings use
$\kap=\kapP$ and appear at the same positions as in Fig.~\ref{fig:four}.

\end{document}